\documentclass[10pt,aps,nobibnotes,noeprint,prl,reprint,superscriptaddress]{revtex4-2}

\usepackage[T1]{fontenc}
\usepackage{graphicx}
\usepackage[allcolors=blue,colorlinks=true]{hyperref}
\usepackage{newtxtext}
\usepackage[varg]{newtxmath}
\usepackage{orcidlink}
\usepackage[range-phrase=-]{siunitx}

\newcommand{\jhu}{William H. Miller III Department of Physics and Astronomy, Johns Hopkins University,\\ 3400 N. Charles Street, Baltimore, MD 21218, United States}
\newcommand{\ipht}{Institut de Physique Th{\'e}orique, CEA, CNRS, Universit{\'e} Paris-Saclay, F-91191, Gif-sur-Yvette Cedex, France}

\newcommand{\aap}{Astron.\ Astrophys.}

\newcommand{\apjs}{\apj\ Suppl.}
\newcommand{\araa}{Ann.\ Rev.\ Astron.\ Astrophys.}
\newcommand{\cse}{Comput.\ Sci.\ Eng.}
\newcommand{\epja}{Eur.\ Phys.\ J.\ A}
\newcommand{\jhep}{J.\ High\ Energy\ Phys.}
\newcommand{\lrr}{Living\ Rev.\ Rel.}
\newcommand{\mnras}{Mon.\ Not.\ R.\ Astron.\ Soc.}
\newcommand{\natast}{Nature\ Astron.}
\newcommand{\natcom}{Nature\ Commun.}
\newcommand{\natmet}{Nature\ Meth.}

\newcommand{\ppn}{Phys.\ Part. Nucl.}

\newcommand{\ptp}{Prog.\ Theor.\ Phys.}

\newcommand{\triggerb}{2024 December 29}
\newcommand{\triggera}{2024 April 22}
\newcommand{\triggerc}{2025 January 2}

\newcommand{\astropy}{\texttt{Astropy}}
\newcommand{\bilby}{\texttt{Bilby}}
\newcommand{\compose}{\texttt{CompOSE}}
\newcommand{\dynesty}{\texttt{DYNESTY}}
\newcommand{\lalsuite}{\texttt{LALSuite}}
\newcommand{\matplotlib}{\texttt{Matplotlib}}
\newcommand{\numpy}{\texttt{NumPy}}
\newcommand{\pandas}{\texttt{pandas}}
\newcommand{\scipy}{\texttt{SciPy}}

\DeclareSIUnit{\parsec}{pc}
\DeclareSIUnit{\year}{yr}

\begin{document}

\title{Detectable gravity modes in coalescing subsolar neutron stars}

\author{Fabian Gittins\orcidlink{0000-0002-9439-7701}}
\email{fgittin1@jh.edu}
\affiliation{\jhu}

\author{Valerio De Luca\orcidlink{0000-0002-1444-5372}}
\email{valerio.deluca@ipht.fr}
\affiliation{\ipht}

\author{Loris Del Grosso\orcidlink{0000-0002-6722-4629}}
\email{ldelgro1@jh.edu}
\affiliation{\jhu}

\author{Emanuele Berti\orcidlink{0000-0003-0751-5130}}
\email{berti@jhu.edu}
\affiliation{\jhu}

\date{December 22, 2026}

\begin{abstract}
Although nuclear theory permits relativistic stars to hold masses of $\approx 0.1 M_\odot$, there have been no confident measurements of subsolar neutron stars. Since gravitational waves are a natural messenger for compact objects, the LIGO-Virgo-KAGRA Collaboration successively performs targeted searches for subsolar binary mergers, so far only yielding tantalizing sub-threshold candidates. We identify a significant feature in the gravitational radiation from inspiralling subsolar neutron-star binaries that has previously been overlooked: the resonant tidal excitation of $g$ modes. Owing to the small compactnesses of subsolar neutron stars, we show that $g$-mode tidal resonances are dramatically enhanced, sourcing phase shifts up to $O(100)$. We estimate that these resonances can be distinguished out to a luminosity distance of $\approx \qty{200}{\mega\parsec}$. We argue that these features are relevant for the imminent IR1 observing run of the LIGO, Virgo and KAGRA interferometers, and that ignoring them may acutely bias parameter inference.
\end{abstract}

\maketitle

\begin{figure}[tp]
    \includegraphics[width=\columnwidth]{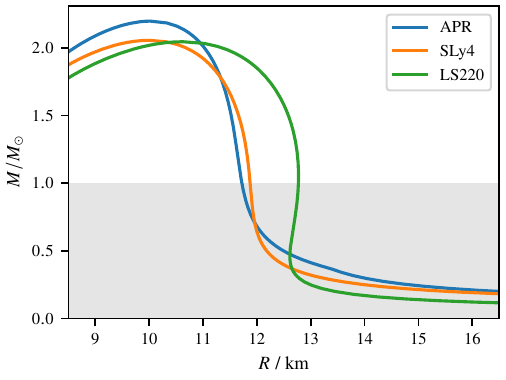}
    \caption{\label{fig:mass-radius}%
    The mass $M$ of a neutron star versus its radius $R$ for three nuclear-matter equations of state at zero temperature: APR~\cite{Schneider:2019vdm}, SLy4~\cite{Schneider:2017tfi}, and LS220~\cite{Schneider:2017tfi}. The equations of state permit neutron stars below $M = M_\odot$, where they extend to notably larger radii and therefore experience enhanced tidal deformations.}
\end{figure}

\textit{Introduction}---%
To date, no neutron star has been confidently measured to have a subsolar mass. The catalogue of observed neutron stars is vast and growing, including the pulsar population~\cite{Ozel:2016oaf} and compact-binary mergers observed with gravitational-wave detectors~\cite{LIGOScientific:2026fov}. With the notable exception of the infamous HESS~J1731-347 object~\cite{Doroshenko:2022nwp}, which has been plagued by systematics~\cite{Alford:2023waw}, the observations are consistent with the canonical astrophysical picture, in which neutron stars are the remnants of core-collapse supernovae. In particular, state-of-the-art supernova simulations have been able to produce neutron stars down to $1.192 M_\odot$~\cite{Muller:2024aod}, close to the observed minimum of $1.174 M_\odot$ in the pulsar binary PSR~J0453+1559~\cite{Martinez:2015mya}. Nevertheless, relativistic stars supported by nuclear matter can theoretically have masses as low as $\approx 0.1 M_\odot$~\cite{1991ApJ...369..422C,Haensel:2002cia}, where the precise minimum depends on the equation of state (see Fig.~\ref{fig:mass-radius}).

There are proposed exotic channels of producing subsolar neutron stars. One suggestion is that tidal disruption in binary neutron stars could lead to extreme mass shedding of the lighter component, reducing its mass to $< M_\odot$~\cite{1977ApJ...215..311C}. Another formation channel is associated with fragmentation in collapsars, through neutron-rich discs generated from the collapse of a rapidly rotating star~\cite{Metzger:2024ujc,Chen:2025uwd}. Both scenarios may form binary systems with subsolar components that emit gravitational waves~\cite{Baibhav:2026zuy, DeLuca:2026eis, Baibhav:2026iny, Baibhav:2026eff}.

The potential existence of subsolar compact objects is of great interest, as their detection would point to either new physics (see, for example, Ref.~\cite{Krnjaic:2026sgl}) or unconventional formation pathways. For this reason, the LIGO-Virgo-KAGRA Collaboration has performed regular searches for subsolar mergers in gravitational-wave data~\cite{LIGOScientific:2018glc,LIGOScientific:2019kan,LIGOScientific:2021job,LVK:2022ydq,LIGOScientific:2026wxz,LIGOScientific:2026kef}. Most recently, the collaboration reported three binary candidates with false-alarm rates below \qty{2}{\per\year}. These candidates have estimated redshifted component masses of $(5.28 M_\odot, 0.85 M_\odot)$, $(1.04 M_\odot, 0.49 M_\odot)$ and $(0.32 M_\odot, 0.23 M_\odot)$ and were observed on \triggera{}, \triggerb{} and \triggerc{}, respectively. Parameter estimation has since been performed on these triggers, suggesting that the \triggera{} event was caused by a noise transient~\cite{Guanga:2026adb}; 
no event has reached the level of significance required to claim detection, but we will consider the other two trigger for illustrative purposes below. We revisit this problem, motivated by the upcoming exceptional six-month observing run, IR1, starting on 2027 January 13.

Tides influence the dynamics of coalescing compact binaries with neutron stars and provide vital information about the equation of state of dense matter~\cite{Flanagan:2007ix}. They are commonly represented by the tidal deformability, which quantifies how readily a body deforms under a static external tidal field sourced by its binary companion and was constrained for the first time in the inaugural binary neutron-star merger, GW170817~\cite{LIGOScientific:2017vwq}. Modern waveform models incorporate also dynamical tides through the adiabatic excitation of the fundamental $f$ mode of the neutron star~\cite{Hinderer:2016eia,Schmidt:2019wrl,Abac:2023ujg, Apostolidis:2026qsg} and non-linear effects~\cite{Pani:2025qxs}. In addition to the $f$ mode, neutron stars host a dense spectrum of low-frequency buoyant $g$ modes that can be resonantly excited by the evolving tidal field in the approach to binary merger~\cite{1994ApJ...426..688R,Lai:1993di,Shibata:1993qc,Kokkotas:1995xe,Pons:2001xs}.

However, the importance of $g$ modes in the dynamics of subsolar compact binaries has not been fully appreciated. It is this issue that we bring to fore in this Letter. We present a systematic analysis of $g$-mode tidal resonances in subsolar neutron stars. We demonstrate that they can drastically alter a compact binary's motion and modify the associated gravitational radiation. For the first time, we show that compositional gravity modes can source orbital phase shifts up to $\Delta \phi \sim O(100)$ for particularly low-mass stars, and we find that these signatures may be within reach during the upcoming IR1 observing run.

\textit{Theory of tidal resonances in coalescing binaries}---%
Consider a binary neutron star with component masses $M_1$ and $M_2$ in a quasi-circular orbit. As the binary inspirals due to the emission of gravitational radiation, its orbital velocity $\Omega$ increases. Each component is immersed in the tidal field of its companion, which has a frequency $|m| \Omega$, where $(\ell, m)$ are spherical harmonic indices encoding the field's angular structure. The tidal driving provokes a mode with frequency $\omega_\alpha$ into resonance when $|m| \Omega \approx \omega_\alpha$. Note that only modes with even $\ell + m$ couple to the tide, and only those with $m \neq 0$ are resonantly excited.

Here, we treat the tide in Newtonian gravity. This is for three reasons: (i)~the relativistic theory of dynamical tides is incomplete at present~\cite{Pitre:2023xsr,Andersson:2025iyd,HegadeKR:2026kku, Gao:2026sbm}; (ii)~our uncertainty in the equation of state of dense matter is greater than the $O(10\%)$ error from neglecting general relativity; and (iii) with masses between $(\numrange{0.1}{1}) M_\odot$ the compactnesses of subsolar neutron stars are $O(\numrange{e-2}{e-1})$, thereby suppressing strong-gravity effects. We also simplify our analysis by assuming that the stars are non-spinning, and we adopt a post-Newtonian description of the inspiral.

Let us examine a tidal resonance on $M_1$ of a quadrupolar mode with frequency $\omega_{1, \alpha}$ and mass moment $\mathcal{I}_{1, \alpha}$. (This analysis ports directly to $M_2$ via an exchange of indices.) During the resonance, the mode grows rapidly at the expense of orbital energy, displacing the orbital phase from $\phi$ to $\phi - \Delta \phi_{1, \alpha}$, where~\cite{Lai:1993di}
\begin{equation}
    \Delta \phi_{1, \alpha} \approx \frac{25 \pi}{4096} \left( \frac{c^2 R_1}{G M_1} \right)^5 \frac{2 M_1^2}{M_2 (M_1 + M_2)} k_{1, \alpha}\,,
    \label{eq:orbital-phase-shift}
\end{equation}
$G$ is Newton's gravitational constant, $c$ is the speed of light, $R_1$ is the star's radius and
\begin{equation}
    k_{1, \alpha} = \frac{2 \pi}{5} \left( \frac{\mathcal{I}_{1, \alpha}}{M_1 R_1^2} \right)^2 \frac{G M_1 / R_1^3}{\omega_{1, \alpha}^2}
\end{equation}
is the mode's tidal Love number~\cite{Flanagan:2007ix,Andersson:2019ahb,Pnigouras:2022zpx,Pitre:2023xsr}. Immediately, we note an important scaling in Eq.~\eqref{eq:orbital-phase-shift} that motivates this Letter: the phase variation grows rapidly with decreasing stellar mass and increasing radius. This makes subsolar neutron stars of particular interest (see Fig.~\ref{fig:mass-radius}). To factor out the dependence on the radius, it is natural to define the tidal deformability of the mode by
\begin{equation}
    \Lambda_{1, \alpha} := \frac{2}{3} \left( \frac{c^2 R_1}{G M_1} \right)^5 k_{1, \alpha}\,.
\end{equation}
While it is well known that subsolar neutron stars possess large stellar tidal deformabilities~\cite{Crescimbeni:2024qrq,Golomb:2024mmt}, it has not been fully appreciated that the oscillation modes will also have substantial tidal deformabilities, and thus enhanced resonances.

The tidal resonance leaves a signature on the gravitational wave emitted by the compact binary. The change in orbital phase given by Eq.~\eqref{eq:orbital-phase-shift} may be approximated as instantaneous, since the resonance-crossing timescale is short compared to the inspiral timescale for light compact binaries~\cite{Flanagan:2006sb}. Under this assumption, the frequency-domain gravitational-wave phase is
\begin{equation}
    \Psi(f) = \Psi_0(f) + \Psi_{1, \alpha}(f)\,,
    \label{eq:gravitational-wave-phase}
\end{equation}
where $\Psi_0$ is a baseline waveform model,
\begin{equation}
    \Psi_{1, \alpha}(f) := \Theta(f - f_{1, \alpha}) \left( 1 - \frac{f}{f_{1, \alpha}} \right) \cdot 2 \Delta \phi_{1, \alpha}
\end{equation}
is the contribution from a single tidal resonance on $M_1$, $f$ is the gravitational-wave frequency, and $f_{1, \alpha} = \omega_{1, \alpha} / [(1 + z) |m| \pi]$ is the observed resonance frequency with redshift $z$. The inclusion of other resonances, including from the companion, can be added linearly to Eq.~\eqref{eq:gravitational-wave-phase}.

We now discuss the relevant oscillations for tidal resonances. Assuming the neutron stars are not disrupted before merger, the contact frequency sets the upper limit of
\begin{equation}
    \Omega \approx 2 \pi \times 493 \left( \frac{M_1 + M_2}{M_\odot} \right)^{1 / 2} \left( \frac{\qty{24}{\kilo\metre}}{R_1 + R_2} \right)^{3 / 2} \, \unit{\hertz}\,,
    \label{eq:contact}
\end{equation}
where $R_2$ is the radius of the second component. Modes with frequencies below the tidal frequency at contact will be resonantly excited as it sweeps upward in the approach to merger. The dominant perturbation is the fundamental $f$ mode, which is known to play an important role in the neutron star's adiabatic tidal response~\cite{Pratten:2019sed,Williams:2022vct,Pratten:2021pro}. However, for typical binaries, the $f$ mode will not reach resonance during the inspiral (see Refs.~\cite{Kuan:2024jnw,Markin:2026sdm} for relativistic simulations of unconventional cases). Below the $f$-mode frequency exists a (formally infinite) spectrum of gravity modes. The $g$ modes can be resonantly excited by the sweeping tide and, in cold neutron stars, are predominantly sourced by weak nuclear interactions~\cite{1992ApJ...395..240R}. These modes are the focus of this study.

\begin{figure*}
    \includegraphics[width=\textwidth]{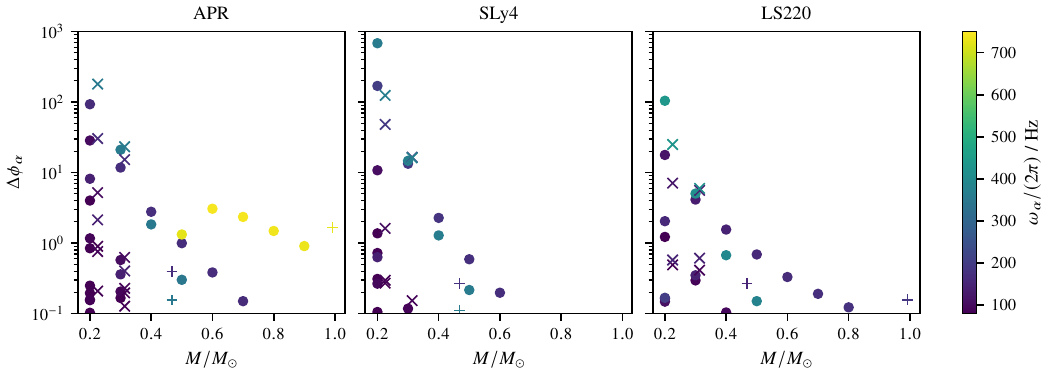}
    \caption{\label{fig:phase-shifts-against-mass}%
    The significance of quadrupolar $g$-mode tidal resonances for the APR, SLy4 and LS220 equations of state. Each point corresponds to a resonantly excited $g$ mode with frequency $\omega_\alpha$ on a neutron star with mass $M$, which sources a shift $\Delta \phi_\alpha$ in the orbital phase. The circular markers assume equal-mass binaries. For illustration, we include with plus and cross markers modes computed from the estimated masses of the \triggerb{} and \triggerc{} triggers, respectively. The high-frequency $g$ modes arising in the APR model are due to a phase transition to a pion condensate. Across the nuclear-matter models, the resonances can be substantial, increasing with reducing mass.}
\end{figure*}

\textit{Gravity modes of subsolar neutron stars}---%
In the stellar-perturbation equations, the condition for $g$-mode oscillations is encoded through the Schwarzschild discriminant~\cite{1989nos..book.....U}
\begin{equation}
    A = \frac{d \ln \rho}{d r} - \frac{1}{\Gamma_1} \frac{d \ln p}{d r}\,,
\end{equation}
where $r$ is the radial coordinate, $\rho$ is the mass density of the fluid, $p$ is the pressure, and $\Gamma_1 = \left( \partial \ln p / \partial \ln \rho \right)_{s, Y_\text{e}}$ is the adiabatic index, determined at fixed specific entropy $s$ and fixed electron fraction $Y_\text{e}$. Here, we have assumed pure neutron-proton-electron matter. If $A = 0$, the $g$ modes are suppressed immediately by nuclear reactions. Neutron stars instead are expected to have $A < 0$, and thus support compositional $g$-mode perturbations.

To determine the relevance of $g$ modes for tidal resonances in subsolar neutron stars, we now compute their spectra with realistic nuclear-matter models. To explore a range, we consider three equation-of-state tables provided in the \compose{} library~\cite{Typel:2013rza,Oertel:2016bki,CompOSECoreTeam:2022ddl}: APR~\cite{Schneider:2019vdm}, SLy4~\cite{Schneider:2017tfi}, and LS220~\cite{Schneider:2017tfi}. Their mass-radius curves are shown in Fig.~\ref{fig:mass-radius}. We note that models with a quark-hadron phase transition would not change the overall picture (aside from introducing interfacial $i$ modes~\cite{1979AcA....29..135G,Finn:1987zoj,1990MNRAS.245..508M,1993ApJ...417..273S,Miniutti:2002bh,Lau:2020bfq,Miao:2023jqe,Counsell:2025hcv,Pereira:2025xsi}). However, they may support even lighter neutron stars, potentially within the reach of next-generation ground-based detectors~\cite{Nemmani:2026ghg}.
For this analysis, we neglect temperature, so our equations of state depend on the mass density $\rho$ and electron fraction $Y_\text{e}$ (see, for example, Refs.~\cite{Hammond:2021vtv,Raithel:2023gct,Gittins:2024jui,Gittins:2024oeh,Raithel:2025geu,Burbridge:2026ged} for studies with finite temperature). For neutron stars formed in collapsar discs, this is a good approximation, as the neutrino-cooling timescale is typically shorter than or comparable to the disc's orbital period~\cite{Chen:2025uwd}. Thermal effects may become important if the stars form already very close to each other, or if neutrino trapping delays compactification~\cite{Cheong:2026ufq}, but we do not expect our results to change dramatically up to mild temperatures.

We compute the oscillation modes of the neutron star using the Dziembowski formulation~\cite{1989nos..book.....U}. The background star maintains global beta equilibrium, which determines the composition $Y_\text{e} = Y_\text{e}(\rho)$. We focus solely on the $\ell = |m| = 2$ $g$ modes that sit below the tidal frequency $2 \Omega$ at binary contact~\eqref{eq:contact}. The perturbation calculation yields the mode's frequency $\omega_\alpha$ and tidal deformability $\Lambda_\alpha$, which leads to the phase change $\Delta \phi_\alpha$ via Eq.~\eqref{eq:orbital-phase-shift}, once the companion's mass is specified.

We summarize the results of the calculation in Fig.~\ref{fig:phase-shifts-against-mass}. As predicted by Eq.~\eqref{eq:orbital-phase-shift}, the lighter the neutron star, the greater the resonance. While the precise mode parameters depend on the equation of state, the broad significance of the $g$-mode resonances is shared across the models. At lower masses, $\Delta \phi_\alpha$ can be very large, reaching $O(100)$. It is also notable that there are multiple resonant $g$ modes for each neutron star, implying that the cumulative effect may be important. There are some qualitative differences between the three matter models: the APR equation of state hosts the highest frequency $g$ modes up to $\omega_\alpha / (2 \pi) \sim \qty{700}{\hertz}$, which are due to the phase transition to a pion condensate~\cite{Schneider:2019vdm}, while SLy4 supports no $g$-mode resonances with $\Delta \phi_\alpha > 0.1$ above $0.6 M_\odot$.

For illustrative purposes, we also compute the $g$-mode spectra based on the \triggerb{} and \triggerc{} triggers~\cite{LIGOScientific:2026kef}. We infer $z$ and $(M_1, M_2)$ using the reported search values in Ref.~\cite{LIGOScientific:2026kef}, while assuming the most favourable binary orientation with respect to the detector network. This provides an upper limit on $z$ and lower limits on $(M_1, M_2)$. The resonances are plotted in Fig.~\ref{fig:phase-shifts-against-mass} and listed in Table~\ref{tab:triggers} for the APR model. Were these triggers astrophysical neutron stars, we see that they could host large $\Delta \phi_\alpha$.

\begin{figure*}
    \includegraphics[width=\textwidth]{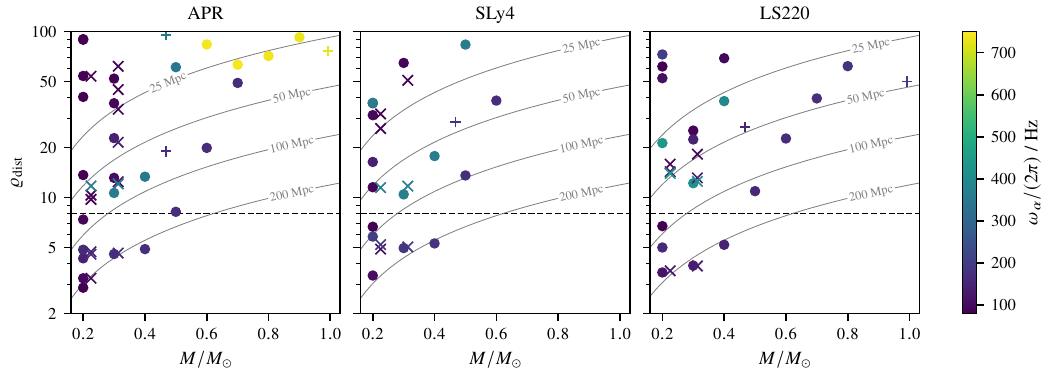}
    \caption{\label{fig:threshold}%
    The signal-to-noise ratio $\varrho_\text{dist}$ at which a quadrupolar $g$-mode resonance is distinguishable in LIGO during IR1 against the neutron-star mass $M$ for the APR, SLy4 and LS220 matter models. A given point corresponds to a $g$ mode, which has frequency $\omega_\alpha$. Circular markers assume equal-mass binaries. The pluses are computed modes for the \triggerb{} event, while the crosses represent the \triggerc{} trigger. The grey lines are curves of constant luminosity distance $d_L$ for equal-mass, optimally oriented binaries, indicating the distance at which these features are measurable. The horizontal line at $\varrho_\text{dist} = 8$ is an approximate diagnostic for when a gravitational-wave signal is considered a real event. These results suggest that all resonances below this threshold would be trivially measurable in a real event, and we find that is always the case for $M < 0.5 M_\odot$.}
\end{figure*}

\begin{table}[tbp]
    \caption{\label{tab:triggers}%
    The quadrupolar $g$-mode resonances of two LIGO-Virgo-KAGRA sub-threshold subsolar events assuming the APR equation of state. The table records the assumed component mass $M$, specific $g$-mode, its frequency $\omega_\alpha$, tidal deformability $\Lambda_\alpha$, orbital-phase shift $\Delta \phi_\alpha$ and the signal-to-noise ratio $\varrho_\text{dist}$ above which the resonance is distinguishable in LIGO during IR1.
    }
    \begin{ruledtabular}
        \begin{tabular}{l c r r r r}
            $M / M_\odot$ & Mode & $\omega_\alpha / (2 \pi)$ / Hz & $\Lambda_\alpha$ & $\Delta \phi_\alpha$ & $\varrho_\text{dist}$ \\
            \hline
            \multicolumn{6}{c}{\triggerb{}} \\
            \hline
    0.99 & $g_1$ & 724.4 &     20.13 &   1.670 &    76.7 \\
         & $g_2$ & 330.4 &      0.04 &   0.003 & 4,043.7 \\
         & $g_3$ & 150.5 &      0.52 &   0.043 &   166.2 \\
    0.47 & $g_1$ & 686.9 &      6.47 &   0.056 & 1,682.5 \\
         & $g_2$ & 347.1 &     18.10 &   0.157 &    95.6 \\
         & $g_3$ & 195.4 &      0.43 &   0.004 & 2,149.9 \\
            \hline
            \multicolumn{6}{c}{\triggerc{}} \\
            \hline
    0.31 & $g_1$ & 354.6 &    499.54 &  23.255 &    12.1 \\
         & $g_2$ & 168.6 &    328.20 &  15.279 &     4.6 \\
         & $g_3$ & 138.7 &      8.64 &   0.402 &    21.5 \\
    0.23 & $g_1$ & 352.1 & 10,414.74 & 180.125 &    11.8 \\
         & $g_2$ & 164.9 &  1,758.47 &  30.413 &     4.6 \\
         & $g_3$ & 141.3 &    123.39 &   2.134 &     4.7 \\
        \end{tabular}
    \end{ruledtabular}
\end{table}

\textit{Imprint on gravitational waves}---%
Next, we explore the impact on the emitted gravitational radiation. We first consider the match $\mathcal{M}$ between two waveforms $h_1$ and $h_2$, defined by
\begin{equation}
    \mathcal{M}(h_1, h_2) := \max_{t_\text{c}, \phi_\text{c}} \frac{( h_1 | h_2 )}{\sqrt{( h_1 | h_1 ) ( h_2 | h_2 )}}\,,
\end{equation}
where $( h_1 | h_2 )$ is the usual noise-weighted inner product~\cite{Veitch:2009hd}. The match is performed by maximizing the inner product with respect to the coalescence time $t_\text{c}$ and phase $\phi_\text{c}$, and quantifies the level of agreement between gravitational waveforms. Conversely, the mismatch $1 - \mathcal{M}$ measures the disagreement. A commonly used criterion is that two waveforms are distinguishable from one another, in a gravitational-wave detector, if the signal-to-noise ratio $\varrho$ exceeds a threshold $\varrho_\text{dist}$, where~\cite{Williams:2022vct,Thompson:2025hhc}
\begin{equation}
    \varrho_\text{dist} := \sqrt{\frac{N}{2 (1 - \mathcal{M})}}
    \label{eq:threshold}
\end{equation}
and $N$ is the number of intrinsic binary parameters. We choose $N = 8$ to represent the mass, tidal deformability, resonance frequency and resonance amplitude of each star.

To forecast for the IR1 observing run, we use the power-spectral densities of LIGO and Virgo representing their achieved sensitivities during the prior O4 observing run~\cite{KAGRA:2013rdx}. Although Virgo is less sensitive, it decreases the mismatch only slightly; in proportion to its share of the network $\varrho^2$. Therefore, it is sufficient to compute the mismatch in one LIGO detector.

We display $\varrho_\text{dist}$ for the $g$ modes we have computed in Fig.~\ref{fig:threshold}. The trend follows Fig.~\ref{fig:phase-shifts-against-mass}: the resonances increase in significance with decreasing mass. It is notable that, for neutron stars with masses $< 0.5 M_\odot$, there are always $g$-mode resonances below $\varrho_\text{dist} = 8$, suggesting that these features may even be detectable for threshold gravitational-wave events during IR1. For optimally oriented events, these signatures may be measurable out to luminosity distances of $d_L \approx \qty{200}{\mega\parsec}$. For masses between $(\numrange{0.5}{0.6}) \, M_\odot$, this decreases to $d_L \approx \qty{100}{\mega\parsec}$, while higher masses would require very nearby mergers.

This exercise reveals that it is not only $\Lambda_\alpha$ that drives a resonance's detectability. As can be seen in Table~\ref{tab:triggers}, the $g_1$ mode typically has the largest $\Lambda_\alpha$, yet its resonance sometimes requires a higher $\varrho_\text{dist}$ than its $g_2$ neighbour. This is because the frequency at which the resonance occurs is important.

Although these results are promising, the signal-to-noise ratio computed via Eq.~\eqref{eq:threshold} is an approximate measure~\cite{Thompson:2025hhc}: while below $\varrho_\text{dist}$ two waveforms are indeed indistinguishable from one another, above this threshold they may still remain indistinguishable under full parameter estimation. Nevertheless, for appreciable signal-to-noise ratio events, our results suggest that $g$-mode tidal resonances will be important.

Finally, to explore resonances in an observing scenario, we simulate a gravitational-wave signal detected by the LIGO-Virgo network. For the baseline waveform, we use the \texttt{TaylorF2} model~\cite{Buonanno:2009zt,Henry:2020ski} as implemented in \lalsuite~\cite{lalsuite}, which includes quadrupolar static tides up to the (effective) seventh post-Newtonian order. We choose this model instead of a more sophisticated \texttt{NRTidalv3} approximant~\cite{Abac:2023ujg} because those waveforms are calibrated to canonical-mass neutron-star binaries. We neglect non-linear and dynamical tides that enter at eighth post-Newtonian order~\cite{Pani:2025qxs,Apostolidis:2026qsg,Valletta:2026loz}, and we leave quantifying their effects for future work. We place the binary at $d_L = \qty{40}{\mega\parsec}$ and optimally orient it with respect to the network. The neutron-star components are endowed with masses $(M_1, M_2) = (0.4 M_\odot, 0.3 M_\odot)$ and described by the APR equation of state. We include only the largest resonance of each star in the signal. The simulated event has a network signal-to-noise ratio $\varrho = 32.8$ and is terminated at the contact frequency. To obtain the expected behaviour across many realizations, we neglect instrumental noise in the data stream.

We analyse the collected data from \qty{20}{\hertz} using the nested-sampling algorithm \dynesty~\cite{Speagle:2019ivv} as implemented in the gravitational-wave inference software \bilby~\cite{Ashton:2018jfp,Romero-Shaw:2020owr}. To optimize the analysis, we use relative binning to approximate the likelihood function~\cite{Cornish:2010kf,Zackay:2018qdy,Krishna:2023bug} and marginalize over $d_L$ and $\phi_\text{c}$. With the exception of the chirp mass, we adopt wide priors, with angles uniform on the sphere. We also sample the contact frequency and assume the ordering $f_{1, \alpha} \geq f_{2, \alpha}$.

\begin{figure}[tbp]
    \includegraphics[width=\columnwidth]{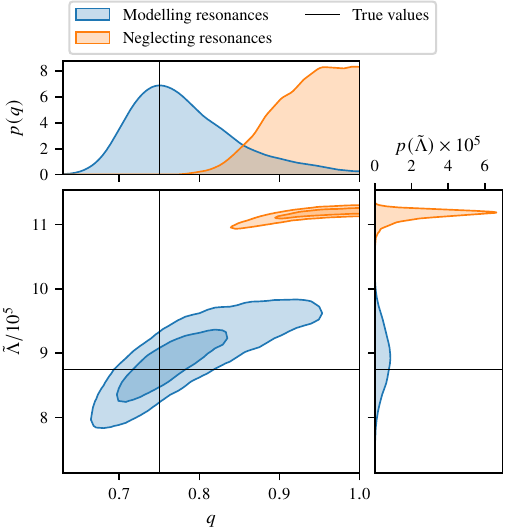}
    \caption{\label{fig:posterior}%
    The posterior probability distribution $p(q, \tilde{\Lambda})$ on the mass ratio $q$ and mass-weighted tidal deformability $\tilde{\Lambda}$ from a simulated signal with $g$-mode tidal resonances. The joint posterior is shaded to indicate the 50\% (inner region) and 90\% (outer region) confidence intervals. The true values (black lines) are recovered well by the gravitational-wave model with resonances (blue distribution). In contrast, the model without $g$ modes (orange distribution) infers very different values, representing a severe bias. The resulting marginalized posterior $p(\tilde{\Lambda})$ is notably narrow, suggesting a more precise measurement than possible, which will spoil downstream equation-of-state constraints.}
\end{figure}

The results from the Bayesian inference are showcased in Fig.~\ref{fig:posterior}. We show the recovered posterior density functions on the mass ratio $q = M_2 / M_1$ and mass-weighted tidal deformability $\tilde{\Lambda}$~\cite{Flanagan:2007ix,Favata:2013rwa} from analysing the simulated data with and without tidal resonances. We find that $q$ and $\tilde{\Lambda}$ are heavily biased when $g$-mode resonances are neglected from the modelling. Since we only consider one resonance per star, this represents a lower bound on the biases. Given that $\tilde{\Lambda}$, in combination with the masses, provides constraints on the equation of state, these results demonstrate a potential systematic error in dense-matter inference.

\textit{Conclusions}---%
We have studied the significance of $g$-mode tidal resonances in subsolar neutron-star binaries. We showed that $g$-mode resonances can be extremely large, with orbital-phase shifts up to $\Delta \phi \sim O(100)$, and found that these features may be detectable during the forthcoming IR1 observing run. Using full Bayesian inference, we demonstrated the severe biases that could arise if mode resonances are neglected, which may introduce systematics into equation-of-state constraints.

While we focused on binaries with two neutron-star components, tidal resonances still appear in neutron star--black hole binaries, which also arise in collapsar models~\cite{Metzger:2024ujc,Chen:2025uwd, Baibhav:2026zuy, DeLuca:2026eis, Baibhav:2026iny, Baibhav:2026eff}. Indeed, some LIGO-Virgo-KAGRA triggers may fall within this category. Although a more massive black-hole partner would penalize the effect, a light black hole would be particularly interesting. A subsolar neutron star--black hole binary may extend the frequency of merger beyond contact, possibly resonantly exciting the $f$ mode. A further avenue for future work would be to explore additional low-frequency modes~\cite{1988ApJ...325..725M}. Finally, it would be important to quantify the role of omitting $g$-modes resonances in current subsolar searches, potentially impacting the number of detected events.

\textit{Note added}---%
While finalizing this manuscript, we became aware of an independent preprint by \citet{Miao:2026ijm} reporting related results. Our two approaches are complementary and agree in order of magnitude, stressing the importance of modelling tidal resonances in subsolar neutron-star binaries. We similarly find that MeV temperatures do not change our conclusions. Crucially, we extend the analysis by systematically exploring the $g$-mode spectrum over a range of masses. We therefore reveal significantly larger phase shifts at lower masses that were not previously known, and show that tidal resonances may even be detectable now for sufficiently nearby events. Additionally, we demonstrate with Bayesian inference that ignoring resonances may hamper parameter estimation.

\textit{Software}---%
\astropy~\cite{2013A&A...558A..33A,2018AJ....156..123A,2022ApJ...935..167A},
\bilby~\cite{Ashton:2018jfp,Romero-Shaw:2020owr,Cornish:2010kf,Zackay:2018qdy,Krishna:2023bug},
\dynesty~\cite{Speagle:2019ivv},
\lalsuite~\cite{lalsuite},
\matplotlib~\cite{Hunter:2007ouj},
\numpy~\cite{Harris:2020xlr},
\pandas~\cite{McKinney:2010nts},
\scipy~\cite{Virtanen:2019joe}.

\textit{Acknowledgements}---%
The authors acknowledge useful discussions with Nils Andersson, Alessandra Corsi and Sizheng Ma.
F.\,G. acknowledges funding from the European Union's Horizon Europe research and innovation programme under the Marie Sk{\l}odowska-Curie Grant Agreement No.~101270420. 
E.\,B. and L.\,D.\,G. are supported by NSF Grants No.~AST-2606672, No.~PHY-2513337, No.~PHY-090003 and No.~PHY-20043, by the Simons Foundation (MPS-SIP-00001698, E.\,B.), by the Simons Foundation International (SFI-MPS-BH-00012593-02), and by the Italian Ministry of Foreign Affairs and International Cooperation Grant No.~PGR01167.
The gravitational-wave inference was performed at the \href{https://www.arch.jhu.edu/}{Advanced Research Computing at Hopkins} core facility, which is supported by the NSF Grant No.~OAC-1920103.

\textit{AI use disclosure}---%
This work was supported in part by an access grant to OpenAI models through the ChatGPT for Academic Researchers programme.
The authors used Claude Code (Opus 5.5, Fable 5.2) to write and execute scripts for numerical calculations. 
All results were systematically reviewed and verified by the authors, who take full responsibility for their integrity and accuracy. None of the text in the manuscript was generated or edited with AI.

\textit{Data availability}---%
The data that support the findings of this study will be made publicly available upon publication.


\bibliography{refs}

\end{document}